\ifdefined\pdfoutput
\pdfoutput=1
\fi
\documentclass[pdflatex,sn-mathphys-num]{sn-jnl}
\usepackage{graphicx,booktabs,array}
\usepackage{amsmath,amssymb,amsthm}
\usepackage{url}
\newtheorem{proposition}{Proposition}
\newtheorem{theorem}{Theorem}
\newtheorem{lemma}{Lemma}
\newtheorem{corollary}{Corollary}
\newcommand{\papertitle}{When a Network Intrusion Detector Calibrates Its Threshold on Its Own Non-Alerts}
\newsavebox{\tablemeasure}
\newenvironment{fitcolumns}{\begin{lrbox}{\tablemeasure}}{\end{lrbox}%
\ifdim\wd\tablemeasure>\linewidth
\resizebox{\linewidth}{!}{\usebox{\tablemeasure}}%
\else\usebox{\tablemeasure}\fi}
\begin{document}
\raggedbottom
\title[Threshold calibration on non-alerts]{\papertitle}
\author[1]{\fnm{Lakhdar} \sur{Kachna}}\email{l.kachna@lagh-univ.dz}
\author[1]{\fnm{Noureddine} \sur{Chaib}}\email{n.chaib@lagh-univ.dz}
\author*[2]{\fnm{Sahraoui} \sur{Dhelim}}\email{sahraoui.dhelim@dcu.ie}
\affil[1]{\orgdiv{LIM Laboratory}, \orgname{University of Laghouat}, \orgaddress{\city{Laghouat}, \country{Algeria}}}
\affil*[2]{\orgname{Dublin City University}, \orgaddress{\city{Dublin}, \country{Ireland}}}

\abstract{A network monitor can retain a full reference buffer while its scores grow stale. We study a quantile threshold that admits only non-alerts to a finite first-in, first-out buffer. We prove that the implemented threshold cannot rise on any score path. With independent, identically distributed continuous negative scores in exact arithmetic, we bound its population quantile after each full replacement. Starting from a 2\% population false-positive rate (FPR), we derive a sharp lower bound of 3.9029\% on the probability of alerting on the next negative after 720 admissions. This bound is attained when updates begin at admission 720. Under the implemented rank schedule with updates beginning at admission 120, we derive a closed-form expression yielding 6.9854\%. We compare threshold rules on 34,560 previously examined UGR'16 minutes, all carrying the BLACKLIST tag. Empirical FPR measures the alert fraction among 33,892 minutes outside the four target attack classes. The archive does not establish that these minutes were benign. Within the non-alert admission grid, validation selected a fixed threshold for each scorer. For the autoencoder this was a fallback. On the Isolation Forest, a matched 720-entry window yielded 1.962\% FPR with all scores admitted and 47.226\% with only non-alerts admitted. For the autoencoder, selective updating added 6,593 alerted minutes. Contiguous runs rose from 1,796 to 3,362, yet groups bridging up to five quiet minutes fell from 619 to 413. Monitoring reference age and added alert minutes alongside group counts exposes both effects.}

\keywords{Network monitoring, intrusion detection, false-positive rate, selective admission, online threshold calibration, alert aggregation}
\maketitle

\section{Introduction}
An intrusion detection system can change its alert stream without changing its anomaly scorer. An operator can hold the scorer fixed and update its cutoff to target a chosen false-positive rate. The difficulty is choosing the reference population. Confirmed negatives may arrive too late for online updates. Using minutes that generated no alert provides an immediate reference, but the current threshold then determines which scores the next threshold can see.

The unit of analysis is the threshold-update rule applied to fixed anomaly-score streams. The two scoring models provide contrasting operating points for examining its consequences. On the same UGR'16 traffic, the Isolation Forest (IF) starts with a low false-positive rate (FPR) and low recall. The autoencoder (AE) already alerts on nearly half of the target-negative minutes at its fixed threshold (STATIC).

Consider a target-negative score just above today's cutoff. It triggers an alert and supplies no evidence to raise tomorrow's cutoff. A lower score can enter immediately and displace an older high score. During an hour of frequent alerts, few records may enter. A reference buffer can remain completely full while becoming operationally stale, so buffer occupancy alone cannot measure reference freshness.

\emph{Contributions.} Proposition~\ref{prop:m3-invariant} establishes that the implemented cutoff cannot rise. For independent, identically distributed continuous negative scores in exact arithmetic, Theorem~\ref{thm:m3-contraction} bounds the contraction of the population quantile over a full replacement for any buffer capacity and nondecreasing rank schedule. From a 2\% population start, Corollary~\ref{cor:m3-fpr} gives a 3.9029\% lower bound on the next-negative alert probability after 720 admissions. Proposition~\ref{prop:m3-firstfill} gives the exact probability of 6.985402\% when updates start at admission 120. Lemma~\ref{lem:m3-age} and Corollary~\ref{cor:m3-replacement} connect admission to reference age and turnover. Figure~\ref{fig:m3burden} compares daily alert rates and volumes, Figure~\ref{fig:m3episodes} shows how added alerts can merge groups, and Figure~\ref{fig:m3fifo} shows how old a full buffer can become.
Three controls examine how the admission rule affects the alert stream. With the same IF scores and 720-entry sliding window (SW720), admitting all scores yielded 1.962\% FPR versus 47.226\% under selective admission (Online Resource~1, Table~S4). Across ten paired IF seeds on the same traffic, selective SW720 raised FPR by 41.868--48.150 percentage points over STATIC (Online Resource~1, Table~S5). On 512 independent stationary Uniform$(0,1)$ streams starting at 2\% population FPR, mean empirical FPR reached 45.067\% over 34,560 ticks (Online Resource~1, Table~S6). This average covers the entire stream. Both first-fill results concern one fresh draw at a random admission time.

\section{Related Work}
\label{sec:related}

\emph{What does an alert measure?}
Sommer and Paxson identified the cost of interpreting detector output as a barrier to operational intrusion detection~\cite{sommer2010outside}.
Yang et al.\ linked network alerts in a security operations center to attack attempts, benign triggers and successful attacks using records about the underlying events~\cite{yang2024soc}.
UGR'16 captures ISP traffic over time~\cite{macia2018ugr}. Its FCParser feature variants aggregate flows by minute, and their construction affects anomaly-detection results~\cite{camacho2025quality}.
This record supports measurements of how long a monitor flags the network and which target labels overlap those flags. Estimating analyst effort would also require assignments, investigations and their durations.

\emph{Which observations update a threshold?}
An Isolation Forest assigns scores through random isolation~\cite{liu2008isolation}, and an autoencoder can score deviations through reconstruction~\cite{sakurada2014anomaly}.
BroadCAE learns a sample-dependent threshold alongside a contrastive cloud-anomaly detector using historical normal and anomalous examples~\cite{zhong2024cloud}. We hold each scoring model fixed, which allows a paired comparison of threshold paths.
SPOT excludes alarms from fitting and extrapolates its alarm level from a generalized Pareto tail. DSPOT estimates a local mean from the last $d$ accepted values, which can span gaps in time~\cite{siffer2017spot}. Our rule uses the retained order statistic itself to set the alarm boundary.
Sun et al.\ instead track a score quantile using confidence sequences and can abstain when a score falls inside the uncertainty band~\cite{sun2024threshold}.
Their method needs no attack labels. Its error criterion compares decisions with an oracle score quantile on independent, continuous, piecewise-stationary scores. Here FPR and recall condition on recorded target labels.
Li and Zhou compare fixed scorers using historical benign-score thresholds, rolling quantiles of earlier unlabeled flows with optional fixed trimming, and evaluation-only oracles. They report realized false positives per million benign flows alongside recall~\cite{li2026budget}. In our rule each score's earlier alert decision determines whether it can enter a later quantile.

\emph{How do decisions change the reference?}
Lakkaraju et al.\ studied settings where decisions determine which outcomes are observed~\cite{lakkaraju2017labels}.
Here both alerted and unalerted minutes retain evaluation labels. Selection acts on which \emph{scores} enter the next reference sample.
Kloft and Laskov analyzed acceptance-dependent updates to an online centroid detector under poisoning~\cite{kloft2012centroid}.
The scalar cutoff studied here can deteriorate even when all arrivals are target-negative.
Bashari et al.\ show in their Naive-Trim example that discarding high-scoring true inliers shifts the retained reference left and can inflate type-I error~\cite{bashari2025trim}. Their Label-Trim procedure verifies suspected outliers before removing them from a calibration cohort. We study repeated selection by the current cutoff as a fixed-capacity FIFO turns over.

\emph{Which quantity is calibrated?}
Gibbs and Cand\`es adapt prediction sets under distribution shift using observed outcomes~\cite{gibbs2024online}.
Martinez Gil et al.\ weight past forecast errors to calibrate anomaly indications in signal monitoring~\cite{martinez2026signal}.
For a forecast-error alarm rate to describe target-negative traffic, its assumed reference distribution must describe those minutes. A coverage guarantee alone does not establish that correspondence.
Krieger et al.\ analyzed the growth of a retained set under sequential percentile selection and the time required to accumulate a given number of records~\cite{krieger2007rank}. Janson studied how thresholds change under rank-based selection in a growing sample~\cite{janson2019hiring}. Our reference grows until the first fill. Each subsequent admission evicts the oldest record. Complete replacement yields a conditional contraction bound via a classical order-statistic law~\cite{david2003order}. We quantify retained-record age, added alert minutes and episode merging on two fixed score streams from the same network trace. The archived comparisons support no performance ranking against these external methods.
\section{Selective admission, threshold decay and reference age}
\label{sec:m3-mechanism}

\subsection{The implemented rule}
Let $s_t$ be the finite score at minute $t$, with larger values indicating greater anomaly. The initial cutoff $\tau_0$ is representable in binary64. The applied threshold $h_t$ depends only on earlier observations, and a rejection leaves the cutoff and buffer unchanged. STATIC fixes $h_t=\tau_0$. The predicted-benign sliding window (PB-SW720) issues an alert when $s_t\ge h_t$ and appends $s_t$ to its reference only when $s_t<h_t$. The reference starts empty and retains the most recent $W=720$ admissions in first-in, first-out (FIFO) order. The cutoff stays at $\tau_0$ until the $120$th admission. Thereafter, for $n$ retained scores in descending order $b_{(1)}\ge\cdots\ge b_{(n)}$, the next applied cutoff is
\begin{equation}
h_{t+1}=\operatorname{succ}\bigl(b_{(k(n))}\bigr),\qquad
k(n)=\max\{1,\lfloor 0.02n\rfloor\}.
\label{eq:m3-rule}
\end{equation}
Here $\operatorname{succ}(b)$ is the binary64 successor toward $+\infty$ \cite{ieee754}. A score tied with $b_{(k(n))}$ stays below this cutoff. At most $k(n)-1$ retained scores lie at or above the new cutoff. This finite-sample property also applies to the initial calibration reference. It supplies no population FPR guarantee.

\begin{center}
\fbox{\begin{minipage}{\dimexpr\linewidth-2\fboxsep-2\fboxrule\relax}
\footnotesize\raggedright
\textbf{PB-SW720 update for each finite score $s_t$}\\
Initialize an empty FIFO of capacity 720 and $h_1=\tau_0$.\\
\textbf{For each minute $t$}\\
\quad Set $h_{t+1}\gets h_t$. Emit an alert if $s_t\ge h_t$.\\
\quad \textbf{If} $s_t<h_t$ \textbf{then}\\
\qquad If full, remove the oldest entry.\\
\qquad Append $s_t$ to the FIFO.\\
\qquad Set $n$ to the new occupancy.\\
\qquad \textbf{If} $n\ge120$ \textbf{then}\\
\qquad\quad Select the $k(n)$th largest score $b$ by~\eqref{eq:m3-rule}.\\
\qquad\quad Set $h_{t+1}\gets\operatorname{succ}(b)$ in binary64.\\
\quad \textbf{If} $s_t\ge h_t$, keep FIFO and threshold unchanged.
\end{minipage}}
\end{center}

\begin{proposition}[Implemented threshold invariant]
\label{prop:m3-invariant}
For any finite binary64 score sequence and the stated initialization and update, $h_{t+1}\le h_t\le\tau_0$. Every STATIC alert therefore also occurs under PB-SW720 on the same score sequence.
\end{proposition}
Thus a paired increase in the number of false or true alerts counts exactly the newly alerted minutes of that class. Older scores can remain above the current cutoff until eviction. Online Resource~1, Section~1.1 gives the proof, including ties.

\subsection{A continuous reference model}
Let $X_t$ be independent, identically distributed (IID) target-negative scores with continuous distribution function $F$. The initial cutoff $\tau_0$ may be fixed or random. The score sequence is independent of $\mathcal H_0=\sigma(\tau_0)$, and $q_0=F(\tau_0)>0$ almost surely.

Start with an empty FIFO of integer capacity $W\ge1$. Admit only scores strictly below the current cutoff, evicting the oldest record on admission if full. Rejections change nothing. Keep $\tau_0$ until admission $n_{\min}$, where $1\le n_{\min}\le W$. From then on, each admission sets the cutoff to the $k(n)$th largest retained score in exact real arithmetic. Here $n$ is the occupancy after insertion and $k(n)\in\{1,\ldots,n\}$ is a fixed nondecreasing schedule on $n_{\min}\le n\le W$.

Write $T_m$ for the tick of admission $m$, with $T_0=0$, and $\mathcal H_m$ for the history through $T_m$, including $\tau_0$. Write $\tau_m$ for the cutoff after admission $m$ and $q_m=F(\tau_m)$. The next fresh negative alerts with conditional probability $1-q_m$.

\begin{theorem}[Contraction over one FIFO replacement]
\label{thm:m3-contraction}
Set $K=k(W)$, $r=W-K+1$ and $c=r/(W+1)$. For each fixed integer $m\ge0$, the next $W$ admissions yield a coupled factor $B_m\sim\operatorname{Beta}(r,K)$, independent of $\mathcal H_m$, such that
\begin{equation}
q_{m+W}\le q_m B_m \quad\text{almost surely}.
\label{eq:m3-block}
\end{equation}
For every integer $\ell\ge0$,
\begin{equation}
\mathbb E[q_{m+\ell W}\mid\mathcal H_m]\le q_m c^\ell .
\label{eq:m3-mean}
\end{equation}
The quantile $q_m$ converges almost surely to zero in admission time.
\end{theorem}
The factor uses the normalized ranks of the same $W$ admissions that replace the buffer. Online Resource~1, Sections~1.2 and~1.3 give the construction and proof.

\begin{corollary}[Alert probability after 720 admissions]
\label{cor:m3-fpr}
For $W=720$, $K=14$ and $q_0=0.98$, the next negative after the first 720 admissions has unconditional alert probability
\begin{equation}
\Pr(X_{T_{720}+1}\ge\tau_{720})\ge 1-0.98(707/721)=201/5150\simeq 3.9029\%.
\label{eq:m3-fpr}
\end{equation}
If $n_{\min}=720$, the first-block coupling satisfies $q_{720}=q_0B_0$ almost surely, so the probability attains the bound.
\end{corollary}

\begin{proposition}[Exact alert probability at first fill]
\label{prop:m3-firstfill}
In the same model, take $W=720$, $q_0=49/50$, $n_{\min}=120$ and $k(n)=\lfloor n/50\rfloor$ for $120\le n\le720$. No eviction occurs through admission 720. Then
\[
\begin{aligned}
\Pr(X_{T_{720}+1}\ge\tau_{720})
 &=1-\frac{49}{50}\frac{119}{121}
       \prod_{j=3}^{14}\frac{49j+1}{49j+2}\\
 &=\frac{98{,}578{,}045{,}798{,}143}{1{,}411{,}200{,}788{,}538{,}200}
 \simeq 6.985402\%.
\end{aligned}
\]
\end{proposition}
Moving activation from admission 720 to 120 raises the exact probability from 3.902913\% to 6.985402\%. The simulated means of 3.9127\% and 6.9520\% (Online Resource~1, Section~5.2) estimate these single-draw probabilities after $T_{720}$, whereas 45.067\% is the whole-stream mean FPR. Before eviction, selection resembles the growing-sample rules of Krieger et al.~\cite{krieger2007rank} and Janson~\cite[Eq.~(1.1) and Lemmas~3.2--3.4]{janson2019hiring}, but activation at rank two requires a separate $\operatorname{Beta}(119,2)$ argument (Online Resource~1, Section~1.6).

\emph{Arithmetic boundary.} Suppose IID binary64 scores take values 1 and 2 with probabilities 0.98 and 0.02, and set $\tau_0=1.5$. Only 1s enter the buffer. Once active, the cutoff remains $\operatorname{succ}(1)$ and the population FPR stays exactly 2\% indefinitely. Proposition~\ref{prop:m3-invariant} still applies. Thus neither \eqref{eq:m3-fpr} nor Proposition~\ref{prop:m3-firstfill} extends to arbitrary score distributions with atoms.

\subsection{The age of a count-based reference}
\begin{lemma}[Oldest record at a calendar tick]
\label{lem:m3-age}
Let $M_t$ count admissions through tick $t$. When the FIFO is full, its oldest record has post-observation age
\begin{equation}
A_t=t-T_{M_t-W+1}.
\label{eq:m3-age}
\end{equation}
In a separate stationary reference with IID Bernoulli admissions of fixed probability $p>0$, the expected newest-to-oldest span at an admission is $(W-1)/p$ ticks. The mean oldest age at an arbitrary stationary tick is $W/p-1$.
\end{lemma}
The latter observation can fall between admissions, in which case time since the last admission adds to the retained span. On a one-minute grid these ages measure elapsed minutes. Before the first admission the age is undefined.

\begin{corollary}[Forward replacement time]
\label{cor:m3-replacement}
In the continuous IID model of Theorem~\ref{thm:m3-contraction}, just after admission $m$ with a full FIFO,
\begin{equation}
\mathbb E[T_{m+W}-T_m\mid\mathcal H_m]\ge W/q_m .
\label{eq:m3-wait}
\end{equation}
\end{corollary}
Every future admission must pass the present cutoff, and further decreases can shrink the admission region. The forward wait concerns replacement of all current records. The observed age in \eqref{eq:m3-age} concerns records already retained. We use the timestamp identity to measure the latter on the network trace.

\begin{figure}[htbp]
\centering
\includegraphics[width=\textwidth]{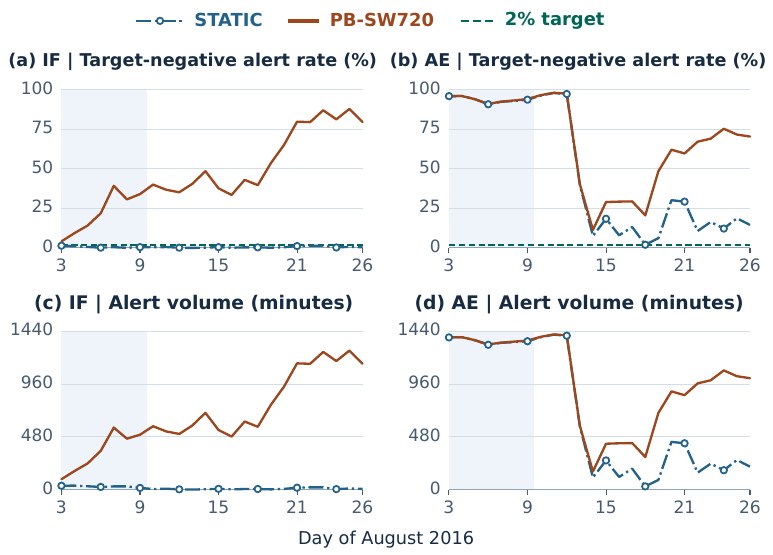}
\caption{Daily target-negative alert rate and alert volume in minutes on the archived
IF and AE score streams. Dashed lines mark the 2\% FPR target. Shading marks August 3--9, the only days with
target-positive minutes. Each FPR uses that day's four-class target-negative support. Every such minute carries BLACKLIST.}
\label{fig:m3burden}
\end{figure}

\begin{figure}[htbp]
\centering
\includegraphics[width=\textwidth]{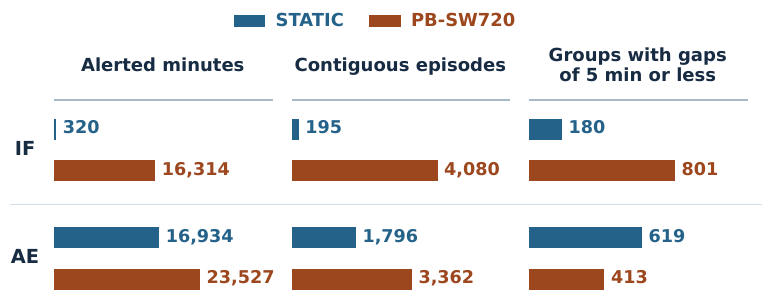}
\caption{Alerted minutes, contiguous runs, and groups bridging at most five
quiet minutes. A column shares its scale across detectors. A minute can
extend a group, connect two groups, or start a new group.}
\label{fig:m3episodes}
\end{figure}

\begin{figure}[htbp]
\centering
\includegraphics[width=\textwidth]{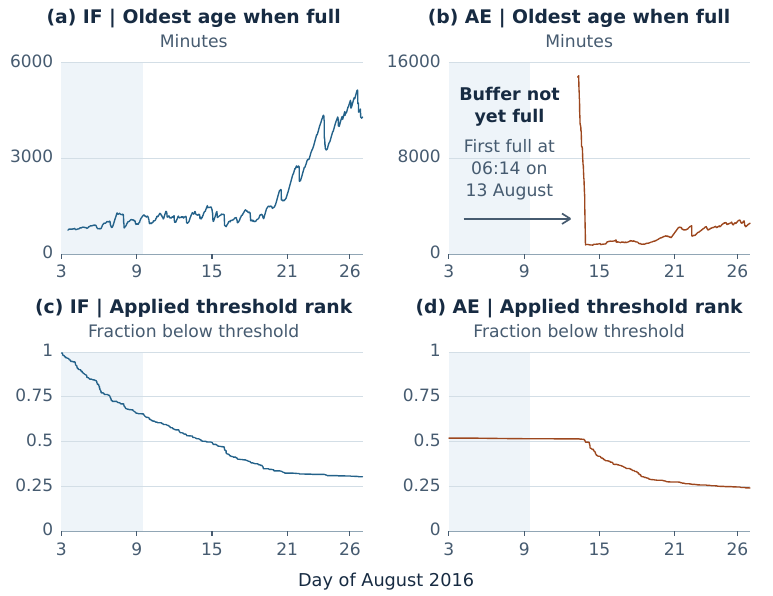}
\caption{Oldest-record age at full occupancy and retrospective cutoff
rank under matched PB-SW720 on each detector's complete set of August target-negative scores
(fraction strictly below the applied cutoff). Panels for age use
different vertical scales. Shading ends at noon on August~9 on the minute axis. The blank start of the AE age trace marks an incompletely filled FIFO. IF age comes from recorded turnover. AE age
comes from saved admissions. On August 13 the AE FIFO first fills at
06:14 and its oldest-record age peaks at 08:15. The last member of the
first full cohort leaves at 21:10. From August 16 onward the median and maximum
ages are 1,809.5 and 2,852 minutes.}
\label{fig:m3fifo}
\end{figure}

\section{Paired measurement on archived monitor outputs}
\subsection{Scorers, partitions, and labels}
We use 134 FCParser features per network-wide minute of UGR'16 v2 \cite{macia2018ugr,camacho2025quality}. A target-positive minute contains a DOS, SCAN11, SCAN44, or NERISBOTNET event. Target-negative means that all four counts are zero. Cross-tabulating the label indicators shows that all 33,892 target-negative minutes and all 668 target-positive minutes had a positive BLACKLIST count. The original UGR'16 methodology tags flows involving listed IP addresses and distinguishes generated attacks from background traffic, which may contain unidentified attacks. The minute representation aggregates these labels across flows \cite{macia2018ugr,camacho2025quality}. A BLACKLIST-positive minute can include legitimate traffic. Its tag identifies neither the cause of a score nor the disposition of an alert. Throughout the network results, FP denotes an alerted minute outside the four-class target. The archive provides no analyst-adjudicated benign denominator.

The Isolation Forest was fitted on 68,783 minutes from March 19 through May 11, 2016, followed by 14,739 target-negative calibration observations ending May 21. Labelled validation spans July 28--August 2 (7,953 negative and 687 positive minutes). The August 3--26 evaluation contains 33,892 negative and 668 positive minutes in common timestamp order for the two detectors. The AE records give the same fit and calibration sizes.

The IF uses 200 trees, seed 7, and raw features \cite{liu2008isolation}. Higher negated \texttt{score\_samples} values are more anomalous. The seed-7 AE has widths 134--128--78--128--134. Its archived StandardScaler centers features using the fit means and divides by the stored fit scales, and its training loss is mean-squared reconstruction error. Its alert score is the unsquared Euclidean reconstruction error in standardized feature coordinates \cite{sakurada2014anomaly}. For both detectors an alert includes equality with the applied cutoff. Their STATIC cutoffs were approximately 0.47555 and 5.23222, respectively. Online Resource~1 gives their full stored values.

\subsection{Selection and diagnostic transfer}
The nominal target was 2\% FPR on target-negative minutes. The calibration rule allocates an integer empirical tail budget. With 14,739 calibration observations it uses the successor of the 294th largest value. The IF recorded 293 exceedances. A later period can have a different score distribution.

Validation compared four update rules: STATIC, sliding windows, drift-triggered updates, and exponential smoothing. The ordered tiers favored settings that met both the FPR and recall constraints, then FPR alone, then recall alone, then neither. Recall could fall by at most ten percentage points relative to validation STATIC. Among settings in the first occupied tier, selection gave priority to the smallest standard deviation of per-period FPR.

The matched SW720 comparison uses the window length $W=720$ from earlier PCA work. Before the IF evaluation on September 22, 2026, the protocol specified the primary IF settings, ten seeds, the calibration rule and the matched comparison. Only the seed-7 initial cutoff was recorded numerically in advance. The October 14, 2026 AE protocol specified STATIC and PB-SW720 for the fixed model. The scoring record gives no execution time. Earlier work had already examined the August interval, so we report descriptive comparisons on these data.

Within each fixed score stream, we compare STATIC with the same matched PB-SW720 rule. The AE provides a high-alert stress case. Its fixed cutoff already yields high FPR and near-saturated recall, whereas the IF misses most positives. These paired comparisons measure how the update changes alerts within each scorer. They cannot rank the detectors or separate the effects of contamination, reference age and censoring.

Table~\ref{tab:m31val} gives the operating points selected within the
predicted-benign grid. For both scorers, validation preferred STATIC to every adaptive candidate in this grid. IF satisfied both validation constraints. Of the 24 AE candidates, four were STATIC entries, one per window setting. Only these four attained the minimum FPR of 86.043\%.
STATIC therefore represented a Tier~2 fallback that preserved recall.
In the separate AE all-admission validation grid, 20 of 24 settings met the 2\% FPR target. The August AE evaluation included only STATIC and matched PB-SW720.

\begin{table}[htbp]
\centering
\caption{Predicted-benign validation selection. The 2\% target applies
to FPR among 7,953 target-negative validation minutes. Recall uses 687
target-positive minutes. PB-SW720 was a matched August diagnostic for
each scorer. Tier~0 meets both constraints. Tiers~1 and~2 meet only the FPR and only the recall constraint, respectively. Tier~3 meets neither.}
\label{tab:m31val}
\footnotesize
\begin{tabular}{llcrr}
\toprule
Scorer & Selected arm & Tier & FPR (\%) & Recall (\%)\\
\midrule
IF & STATIC & 0 & 0.440 & 21.834\\
AE & STATIC & 2 & 86.043 & 97.234\\
\bottomrule
\end{tabular}
\end{table}

\subsection{Operational estimands}
We use FPR as shorthand for the target-negative alert rate. For each arm we divide false alerts by target-negative minutes, true alerts by target-positive minutes, and true alerts by alerted minutes to obtain FPR, recall and precision. The fraction of all minutes alerted measures absolute burden. Given alert nesting, the incremental precision is $\Delta\mathrm{TP}/(\Delta\mathrm{TP}+\Delta\mathrm{FP})$. Counts are exact for the observed window.

We count a minute once even when several target classes occur together. For the operational comparison, we also count contiguous runs and groups of runs separated by at most five quiet minutes. Both counts use the full chronology, so an episode can cross midnight. This distinction matters when an extra alert connects two earlier runs.

For day-deletion sensitivity, we recompute pooled counts without the omitted calendar day or attack-active day while keeping the alert decisions from the full run. This measures the sensitivity of the pooled counts to that day's contribution. Recall is undefined in a reporting period without target-positive minutes. Temporal dependence, shared traffic and persistent buffer state limit the interpretation of such deletions.
\section{Operational consequences on the paired alert paths}
\subsection{Two starting operating points}
Table~\ref{tab:m3paired} compares validation-selected STATIC with the
matched predicted-benign diagnostic (PB-SW720). IF STATIC missed 527 of
668 target-positive minutes. Lowering its cutoff detected 167 additional
target-positive minutes and alerted on 15,827 additional minutes outside the four-class target.
The FPR difference was 46.698 percentage points (pp) and the recall
difference was 25.000~pp. Only 167 of the 15,994 additional minutes
were target-positive (1.044\% incremental precision). For AE, the
starting cutoff already alerted on 48.014\% of target-negative minutes.
PB-SW720 added 6,592 alerted target-negative minutes and one alerted target-positive minute,
giving 0.0152\% incremental precision. Its 99.102\% recall therefore
came with a 67.464\% false-positive rate at this operating point.

\begin{table}[htbp]
\centering
\caption{August 3--26 outcomes on 33,892 target-negative and 668 target-positive minutes. Every target-negative minute carries BLACKLIST. FP measures an alert outside the four-class target. PB denotes the matched PB-SW720 diagnostic.}
\label{tab:m3paired}
\setlength{\tabcolsep}{4pt}\footnotesize
\begin{tabular}{lrrrr}
\toprule
 & \multicolumn{2}{c}{Isolation Forest} & \multicolumn{2}{c}{Autoencoder}\\
\cmidrule(lr){2-3}\cmidrule(lr){4-5}
Measure & STATIC & PB & STATIC & PB\\
\midrule
True positive & 141 & 308 & 661 & 662\\
False positive & 179 & 16,006 & 16,273 & 22,865\\
True negative & 33,713 & 17,886 & 17,619 & 11,027\\
False negative & 527 & 360 & 7 & 6\\
Alerted minutes & 320 & 16,314 & 16,934 & 23,527\\
Target-negative alert rate (\%) & 0.528 & 47.226 & 48.014 & 67.464\\
Recall (\%) & 21.108 & 46.108 & 98.952 & 99.102\\
Precision (\%) & 44.063 & 1.888 & 3.903 & 2.814\\
Alert rate (\%) & 0.926 & 47.205 & 48.999 & 68.076\\
\bottomrule
\end{tabular}
\end{table}

\subsection{Daily and period-specific alert volume}
Figure~\ref{fig:m3burden} pairs each day's decisions. IF STATIC had
observed target-negative FPR at or below 2\% on all 24 days. PB-SW720
exceeded 2\% on every one of those same days. This finding describes
one previously examined, temporally dependent series, and the pooled
STATIC recall was only 21.108\%. On August 3--9, which contained all
668 target-positive minutes, IF added alerts on 2,014 target-negative and 167 target-positive minutes. During August 10--26 it added another 13,813 alerts outside the target. AE added alerts on 15 target-negative minutes and one target-positive minute in the first period, then on 6,577 target-negative minutes in the second. Recall has no denominator
in the second period.

On August 3--13, AE STATIC and PB-SW720 alerted on 13,578 and 13,607 of 15,172 target-negative minutes (89.494\% and 89.685\%). Counting all minutes, STATIC alerted on 14,239 of 15,840 (89.893\%). On August 14--26, all 18,720 minutes were target-negative. STATIC alerted on 2,695 (14.396\%) and PB-SW720 on 9,258 (49.455\%). Thus 6,563 of the AE's 6,592 additional target-negative alerts occurred after August 13. We do not attribute the shift in the STATIC alert rate to a specific cause.

Omitting any one calendar day from the saved paths leaves IF's pooled
FPR difference between 44.906 and 48.525~pp, and AE's between 17.515
and 20.307~pp. Omitting any one target-positive day leaves a recall
difference of 22.924--26.512~pp for IF and 0--0.181~pp for AE. AE's
single additional true alert occurred on August~8. Online Resource~1 gives
class supports, period comparisons and the deletion estimands.

\subsection{Episode counts can reverse the burden comparison}
A contiguous episode ends on its final alerted minute. A second definition
groups runs separated by at most five consecutive quiet minutes. Both
operate across midnight. Figure~\ref{fig:m3episodes} shows that IF grew
from 195 to 4,080 contiguous runs and from 180 to 801 five-minute-gap
groups. AE grew from 1,796 to 3,362 contiguous runs, yet the five-minute
rule produced \emph{fewer} groups (619 to 413) despite 6,593 more
alerted minutes. In AE, 74 adaptive groups joined multiple STATIC
groups, removing 385 group boundaries. Another 179 groups contained
no STATIC alert. These counts explain the net change of $179-385=-206$.
For example, between 15:32 and 15:45 on August 13, two STATIC groups
containing four alerted minutes became one adaptive group containing
six. Its calendar span also includes quiet minutes. Online Resource~1, Table~S8 reports group counts for the other quiet-gap allowances. The archived flags
are network-wide. There are no incident identifiers, SOC tickets,
handling times or analyst dispositions from which to infer workload.

\subsection{A full FIFO can retain old evidence}
The IF turnover record and the AE admissions allow us to measure the
age of the oldest member after each minute. IF admitted 18,246 minutes
(52.80\%), first filled at 12:33 on August~3, and remained full for
33,807 minute bins. Its median full-buffer age was 1,213 minutes and
its maximum was 5,140. AE admitted 11,033 minutes (31.92\%). Its FIFO
first filled ten days into the trace and remained full for 19,786
minute bins. Over all those bins its median age was 1,514 minutes.
Figure~\ref{fig:m3fifo} distinguishes two sources of large AE ages.
At the 14,895-minute peak the buffer still held the first 720 admissions,
including the observation at 00:00 on August~3. After that original
cohort had turned over, the oldest retained record was often substantially older than the 719 minutes under uninterrupted one-per-minute admission. Over the 15,840 minutes of August 16--26, the oldest AE
record had median age 1,809.5 minutes and maximum age 2,852.

The applied IF and AE cutoffs decreased strictly 731 and 412 times,
respectively, with no recorded increases.

\subsection{Admission controls and a stationary reference}
Table~\ref{tab:evidence} links the analytical results to the comparisons that address each operational question. Table numbers prefixed by S refer to Online Resource~1.

\begin{table}[htbp]
\centering
\caption{Questions addressed by the paired and controlled comparisons}
\label{tab:evidence}
\footnotesize
\renewcommand{\arraystretch}{1.16}
\begin{tabular}{@{}p{.57\linewidth}@{\hspace{.03\linewidth}}p{.40\linewidth}@{}}
\toprule
\textbf{Question} & \textbf{Evidence}\\
\midrule
Can the cutoff rise? & Proposition~\ref{prop:m3-invariant}, Online Resource~1, Table~S7\\
Can stationary scores drive decline? & Theorem~\ref{thm:m3-contraction}, Online Resource~1, Table~S6\\
What changes if all scores enter? & Matched IF arms, Online Resource~1, Table~S4\\
Does the FPR increase persist across seeds? & Ten IF pairs, Online Resource~1, Table~S5\\
How old is the oldest retained score? & Lemma~\ref{lem:m3-age}, Fig.~\ref{fig:m3fifo}\\
Can more alerts form fewer groups? & Fig.~\ref{fig:m3episodes}, Online Resource~1, Table~S3\\
\bottomrule
\end{tabular}
\end{table}

At seed~7 the matched IF comparison holds the scorer, initial cutoff,
and 720-admission update fixed. Predicted-benign admission yielded
47.226\% target-negative FPR and 46.108\% recall. Admitting all finite
scores, including alerted scores, gave 1.962\% and 22.156\%. Both
rules can operate on scores alone. Admitting every true target-negative
minute gave 2.458\% and 26.048\%. This last diagnostic requires the
true target mask at the time of admission. The separately
validation-selected all-admission EWMA ($W=720$, $\lambda=0.20$)
yielded 1.986\% and 22.305\%. Changing admission affects which tail
scores survive, how rapidly the buffer turns over, and which
target-positive observations enter it.

Across ten IF scorer seeds, PB-SW720 increased observed FPR relative
to the same seed's STATIC point by 41.868--48.150 percentage points
(median 46.394). STATIC met 2\% on nine seeds, with recall only
18.563--25.898\% across all ten. Matched all-admission SW720 met 2\%
on seven seeds. Predicted-benign and oracle SW720 each met it on zero.
The ten scorers vary model randomization on the same traffic and labels.

An archived controlled experiment isolates a different question. Can
the update produce a large alert rate from a correctly calibrated
population start with no attacks or distribution change? Across 512
independent replicate streams of 34,560 IID Uniform$(0,1)$
target-negative scores, the initial cutoff 0.98 gives exactly 2\%
population FPR. Predicted-benign SW720 gave a mean whole-stream FPR of
45.067\%, with between-stream standard deviation 1.050 percentage
points. The Monte Carlo standard error was 0.046 percentage points, and the 95\% Monte Carlo interval for the mean was 44.976--45.158\% (Online Resource~1, Table~S6). Online Resource~1, Section~5 reports sensitivity to warm-up, capacity and score order. This finite-horizon average establishes that selective updating
can suffice for deterioration under the specified stationary reference.
The network measurements concern labelled mixed traffic and do not
identify its causes in the same way.

\section{Implications for managing a detector}
Selective admission excludes upper-tail evidence that could raise the cutoff. Admitting every score restores that evidence but also lets target-positive observations influence later thresholds. The all-admission comparison measures the combined effect of the change in reference composition and turnover. We did not evaluate deliberate contamination or establish a robust deployment policy.

Once the cutoff falls, even a return to the original score distribution cannot make this rule raise it. An operator can monitor the five quantities in Table~\ref{tab:monitor} before labels arrive. Running the frozen initial cutoff in parallel on the same scores identifies exactly which minutes the update adds, because every STATIC alert survives. A falling group count can accompany a rise in alerted minutes when new alerts bridge gaps.

\begin{table}[htbp]
\centering
\caption{Monitoring selective updates before labels arrive}
\label{tab:monitor}
\footnotesize
\renewcommand{\arraystretch}{1.18}
\begin{tabular}{@{}>{\raggedright\arraybackslash}p{.35\linewidth}@{\hspace{.04\linewidth}}>{\raggedright\arraybackslash}p{.61\linewidth}@{}}
\toprule
\textbf{Observable} & \textbf{Operator interpretation}\\
\midrule
Applied threshold trajectory & Each drop is irreversible while this update rule remains in force.\\
Admission fraction & The share of minutes admitted shows how quickly new evidence enters.\\
Age of the oldest record & Elapsed time since its arrival measures the calendar age of the reference.\\
Extra alerts relative to a frozen shadow threshold & Count minutes that trigger only the adaptive rule to measure added alert volume.\\
Alerted minutes, runs and groups & Compare all three counts to detect increased activity hidden by episode merging.\\
\bottomrule
\end{tabular}
\end{table}

Freezing the current threshold stops further descent but preserves any decline so far. Rolling back to the initial threshold restores STATIC decisions on the same scores. Neither action guarantees future FPR compliance. The negative-score distribution can change, and the AE already had high STATIC FPR.

Measuring target-negative FPR requires labels. The complement of the full-window negative-score rank in Fig.~\ref{fig:m3fifo} gives the FPR a single fixed cutoff would have across all August negatives. The moving cutoff's realized FPR counts the actual decisions minute by minute. The archive establishes no alarm lead time, operator response, or benefit from a particular safeguard.

Our network evidence comes from one previously examined ISP stream. All 33,892 minutes outside the four target classes carry the contextual BLACKLIST tag. We can count how many alerts missed the stated target, but the archive cannot establish how many an analyst would dismiss. In the IF controls, changing admission can change tail representation, throughput, age and attack contamination together. The observed differences cannot assign each factor a separate causal effect. The two scorers see the same traffic, and all labelled target positives occur in the first seven days. Independent deployment validation is unavailable. Class prevalence, score distributions and incident response practices can differ across networks. Online Resource~1 documents the provenance and limits of each comparison.

\section{Conclusion}
When a count-FIFO threshold is updated from its own non-alerts using the conservative order statistic studied here, every STATIC alert survives. The accepted-observation clock explains how a cutoff can contract even on an ideal stationary stream, while the calendar clock measures how old the retained evidence actually is. On the two archived detector paths, the extra alerts consisted predominantly of target-negative minutes. Reporting the starting recall, the additional alerted minutes inside and outside the target union, the grouping rule and the age of the reference set makes the monitoring trade-off visible.

\backmatter
\section*{Supplementary information}
\noindent\textbf{Online Resource 1 (appended below).} Proofs, paired operating points, temporal and grouping sensitivity, stationary simulations, additional diagnostics and evidence provenance.

\section*{Statements and Declarations}

\subsection*{Funding}
The authors declare that no funds, grants, or other support were received during the preparation of this manuscript.

\subsection*{Competing Interests}
The authors have no relevant financial or non-financial interests to disclose.

\subsection*{Author Contributions}
All authors contributed to the study conception, design, analysis, and manuscript preparation. All authors read and approved the final manuscript.

\subsection*{Data and Code Availability}

The UGR'16 v2 minute-level data are available from
the dataset providers in the FCParser representation
described in~\cite{macia2018ugr,camacho2025quality}.
Access to and redistribution of the underlying dataset
are governed by the providers' terms. The public code
package does not redistribute the dataset.

The stationary simulation is self-contained. The
standalone code package includes data retrieval
instructions, the ordered list of 134 features, the
four-class target definition, the binary64 threshold
update implementation, evaluation scripts, random
seeds, and software environment specifications.
It is available under the MIT License at
\url{https://github.com/flahadhaia-blip/non-alert-threshold-calibration}.

Exact replay of the network comparisons requires the
original ordered score streams and labels, which are
excluded from the public code package. These materials
are available from the corresponding author upon
reasonable request, subject to applicable data-sharing
restrictions.

\subsection*{Acknowledgments}
During the preparation of this work, the authors used large language model assistants (OpenAI ChatGPT, OpenAI Codex, Anthropic Claude, and Google Gemini) to support code implementation, verification checks, and language editing. The authors independently reviewed and validated all mathematical proofs, software, and empirical results and take full responsibility for the final manuscript.

\bibliography{references}

\clearpage
\setcounter{section}{0}
\setcounter{subsection}{0}
\setcounter{equation}{0}
\setcounter{table}{0}
\setcounter{figure}{0}
\renewcommand{\thetable}{S\arabic{table}}
\renewcommand{\thefigure}{S\arabic{figure}}
\renewcommand{\theequation}{S\arabic{equation}}
\renewcommand{\theHsection}{S\arabic{section}}
\renewcommand{\theHsubsection}{\theHsection.\arabic{subsection}}
\renewcommand{\theHequation}{S\arabic{equation}}
\renewcommand{\theHtable}{S\arabic{table}}
\renewcommand{\theHfigure}{S\arabic{figure}}
\begin{center}
{\Large\bfseries Supplementary Material (Online Resource 1)\par}
\end{center}
\noindent Online Resource~1 gives the proofs behind the threshold and memory results, the operating-point and temporal comparisons supporting the main text, and the limits of the historical and synthetic evidence. All clock times refer to the timestamps in the respective archives.
\section{Proofs for the selective-admission FIFO}
\label{sec:m3-proofs}

\subsection{Arithmetic and decision order}
The decision on observation $t$ uses the existing cutoff $h_t$. Only a finite score strictly below $h_t$ is admitted. The FIFO starts empty, retains at most $W=720$ admissions and activates at $n_{\min}=120$. With $n$ entries the descending rank is $k(n)=\max\{1,\lfloor0.02n\rfloor\}$. A rejected score leaves the buffer and the cutoff unchanged. These are the parameters of Proposition~1. For Theorem~1, take any integer capacity $W\ge1$, activation count $n_{\min}\in\{1,\ldots,W\}$ and fixed nondecreasing integer schedule $1\le k(n)\le n$ on the active occupancies. In this model, use the order statistic itself as the cutoff in exact real arithmetic.

\emph{Proof of the implemented invariant (Proposition 1).}
During warm-up every retained score lies strictly below the representable initial cutoff $\tau_0$. At first activation the successor of the selected boundary is therefore at most $\tau_0$. Once active, write $b$ for the previous $k(n)$th largest score, so $h_t=\operatorname{succ}(b)$. At most $k(n)-1$ entries meet or exceed $h_t$. An accepted insertion is below $h_t$. Any FIFO deletion can only reduce the number meeting or exceeding it. The updated occupancy $n'$ equals $n$ or $n+1$, so $k(n')\ge k(n)$. The new boundary lies strictly below $h_t$ and its successor is at most $h_t$. Induction proves $h_{t+1}\le h_t\le\tau_0$ and hence the inclusion of STATIC alerts. The proof admits repeated scores and older entries above the applied cutoff.

\emph{Monotonicity for Theorem~1.} Under the exact-real rule $h_t=b$, use the count \emph{strictly above} $b$ in the same argument. It is at most $k(n)-1$, so the new boundary is at most $b$. At first activation it is strictly below $\tau_0$. Thus both versions have the required monotonicity.

\subsection{The next accepted rank at a stopping time}
Let $X_t$ be IID finite target-negative scores with continuous distribution function $F$, independent of $\mathcal H_0=\sigma(\tau_0)$ for a fixed or random initial cutoff $\tau_0$. Write $T_m$ for the tick of admission $m$, $\tau_m$ for the cutoff after it, $\mathcal H_m$ for the history through that tick and $q_m=F(\tau_m)$, including $\tau_0$ in the history. Set $T_0=0$ and assume $q_0>0$ almost surely. The variables $U_t=F(X_t)$ are IID uniform on $(0,1)$ up to null endpoints. A future draw is admitted exactly when $U_t<q_m$ up to a null event while the cutoff stays fixed, including when $F$ has flat regions. At any finite $T_m$ the fresh tail has its original independent law given $\mathcal H_m$. Indeed, intersect any event in that history with $\{T_m=t\}$ and apply independence after deterministic tick $t$, then sum over $t$.

Set $G_{m+1}=T_{m+1}-T_m$ and $V_{m+1}=U_{T_{m+1}}/q_m$. Given the current history with $q=q_m>0$, the next acceptance follows $g-1$ rejections. For $g\ge1$ and $0\le v\le1$ this gives
\begin{equation}
\Pr(G_{m+1}=g,\ V_{m+1}\le v\mid\mathcal H_m)
     =(1-q)^{g-1}qv .
\label{eq:m3s-stop}
\end{equation}
Consequently the wait has the geometric law on positive integers and the normalized rank has the uniform law independently of this wait conditional on $\mathcal H_m$. In score units the accepted draw has conditional distribution function $\min\{F(x),q\}/q$. In particular, the next wait is finite almost surely. Afterward the cutoff either persists or equals an accepted order statistic with positive population rank. Starting at $q_0>0$, induction and a countable intersection therefore give $q_m>0$ and $T_m<\infty$ almost surely for every finite $m$.

Since the conditional uniform law of $V_{m+1}$ is the same for every history, successive conditioning shows that $V_{m+1},\ldots,V_{m+W}$ are jointly IID uniforms independent of $\mathcal H_m$. The raw accepted ranks $U_{T_j}=q_{j-1}V_j$ share the adaptive cutoff history. Earlier accepted values may also influence later waits.

\subsection{Full replacement and conditional domination}
After $W$ further admissions the entire FIFO contains those new scores, including for a block starting before first fill. The endpoint is active since $m+W\ge W\ge n_{\min}$. Set $K=k(W)$ and $r=W-K+1$. At the endpoint $q_{m+W}$ is the $r$th smallest of the new population ranks, since applying $F$ preserves their order. For $i=1,\ldots,W$, the $i$th accepted rank in the block is
\[
Y_i=q_{m+i-1}V_{m+i}\le q_m V_{m+i}.
\]
An order statistic is nondecreasing in each argument. Thus $q_{m+W}\le q_m B_m$ on this path when $B_m$ is the $r$th smallest of the same $W$ normalized ranks. Conditional on $\mathcal H_m$, at least $r$ such ranks must be at most $x$ for $B_m\le x$. Hence on $0\le x\le1$,
\begin{equation}
\Pr(B_m\le x\mid\mathcal H_m)
  =\sum_{j=r}^{W}\binom{W}{j}x^j(1-x)^{W-j}.
\label{eq:m3s-beta}
\end{equation}
This is the $\operatorname{Beta}(r,W+1-r)=\operatorname{Beta}(r,K)$ distribution, independent of the starting history. It gives a conditional upper-tail bound for $q_{m+W}/q_m$. An externally drawn independent beta variate could fall below a realized positive ratio. The almost-sure inequality uses precisely the coupling above.

The beta mean is $c=r/(W+1)<1$. Taking conditional expectations gives $\mathbb E[q_{m+W}\mid\mathcal H_m]\le q_m c$. At the end of each successive block, the tower property gives
\[
\begin{aligned}
\mathbb E[q_{m+(\ell+1)W}\mid\mathcal H_m]
 &=\mathbb E\big[\mathbb E[q_{m+(\ell+1)W}\mid\mathcal H_{m+\ell W}]
       \mid\mathcal H_m\big]\\
 &\le c\,\mathbb E[q_{m+\ell W}\mid\mathcal H_m]\le q_m c^{\ell+1},
\end{aligned}
\]
where the last step follows by induction from $\ell=0$. This argument requires no independence between overlapping blocks. The nonnegative, nonincreasing sequence $q_m$ has a limit $q_\infty$. Since $\mathbb E[q_\infty]\le c^\ell\mathbb E[q_0]$ for every $\ell$, this limit is zero almost surely. The raw scores may have a nonzero lower endpoint.

\emph{Proof of Corollary~1.} For $W=720$ and $K=14$, $r=707$ and $c=707/721$. At $q_0=0.98$ the fresh draw after $T_{720}$ therefore satisfies
\[
 \Pr(X_{T_{720}+1}\ge\tau_{720})
 =1-\mathbb E[q_{720}]\ge 1-0.98(707/721)=201/5150.
\]
When $n_{\min}=W$, all first $W$ admissions use $\tau_0$. Thus $Y_i=q_0V_i$ for each $i$ in that block and $q_W=q_0B_0$ almost surely. Equality follows for the unconditional probability. The conditional probability $1-q_W$ still varies across histories.

The observation at $T_{720}$ itself did not alert. The elapsed time to that admission is random. Since $T_m<\infty$ almost surely for every finite $m$, the admission count tends to infinity on an infinite stream. The qualitative quantile limit thus holds in calendar time as well. The expectation bound uses blocks of admissions and gives no fixed hourly rate.

\subsection{A boundary with ties}
Take binary64 scores $X=1$ with probability $0.98$ and $X=2$ otherwise, independently each tick. Set $\tau_0=1.5$. Only 1s enter, and every active threshold equals the representable successor of 1. All 2s continue to alert, so the FPR is exactly 2\% for every subsequent tick. The population start alone cannot justify applying the continuous contraction bound to rounded observations.

\subsection{Past age and forward turnover}
Let $M_t$ be the admission count through $t$. Once full, the post-observation FIFO holds the entries indexed by $M_t-W+1,\ldots,M_t$. Its oldest age in elapsed tick intervals decomposes as
\begin{equation}
A_t=(t-T_{M_t})+
\sum_{j=M_t-W+2}^{M_t}(T_j-T_{j-1}).
\label{eq:m3s-agesum}
\end{equation}
This equals $t-T_{M_t-W+1}$ by telescoping. In an empty-start buffer with $0<M_t<W$ the age is $t-T_1$. It is undefined at $M_t=0$. These are timestamp identities for arbitrary admission paths. A pre-update convention would instead examine the preceding buffer.

For a fixed-probability benchmark, consider a two-sided stationary IID Bernoulli admission process with $0<p\le1$. At a tick known to be an admission, scan backward from the preceding tick. The $W-1$ gaps to earlier admissions are independent geometric$(p)$ waits with mean $1/p$. Their sum has mean $(W-1)/p$. At an arbitrary stationary tick the backward search includes that tick, and the number of inspected ticks through the $W$th success is $A_t+1$. Its negative-binomial mean is $W/p$, so $\mathbb E[A_t]=W/p-1$. In particular at $p=1$ the oldest age is $W-1$ intervals and changing the entire contents takes $W$ future intervals.

Finally, in the adaptive continuous model start just after a full-buffer admission $m$. On the same future uniform draws, mark all ticks with $U_t<q_m$ while holding this marking cutoff fixed. Every actual admission is marked, by monotonicity and the common fresh draws. Conditional on $\mathcal H_m$ the marks are independent Bernoulli$(q_m)$. The time to the $W$th mark is therefore no greater than $T_{m+W}-T_m$, giving
\[
\mathbb E[T_{m+W}-T_m\mid\mathcal H_m]\ge W/q_m .
\]
This one-sided result allows an extended expectation. At $q_m=0$ replacement would stop, a state excluded at finite epochs by the model assumptions. The observed pooled admission fraction of a dependent mixed stream cannot be substituted for a stationary $p$ or a conditional $q_m$. For irregular observation grids, elapsed-time means also need a model of the observation times.

\subsection{Exact probability at first fill (Proposition 2)}
\label{sec:firstfill}
Take $W=720$ and $q_0=49/50$. Index updates by admissions. The buffer grows from zero to 720 without eviction, so admission count and occupancy coincide throughout the proof. Write $k_n=0$ before activation, including $k_0=0$, and $k_n=\lfloor n/50\rfloor$ for $120\le n\le720$. Ranks are distinct almost surely.

\emph{Conditioning on the cutoff history.}
Section~1.2 gives a fresh uniform $V_n=U_{T_n}/q_{n-1}$ independent of the full history $\mathcal H_{n-1}$. For the retained sample we condition only on $\mathcal C_n=\sigma(q_0,\ldots,q_n)$. We show that, given $\mathcal C_n$, the unordered collection of the $n-k_n$ retained ranks strictly below $q_n$ has the law of an unordered IID sample from $(0,q_n)$ with uniform distribution. The full history would reveal those ranks.

We use the following order-statistic fact. For $N$ IID uniforms on $(0,1)$ the sorted values have density $N!$ on the increasing simplex. Conditional on the $a$th smallest being $v$, the simplex splits into ordered regions below and above $v$. Integrating out the upper coordinates and normalizing gives density $(a-1)!/v^{a-1}$ on the lower ordered region. Thus the lower values have the law of the sorted sample of $a-1$ independent uniforms on $(0,v)$. The order statistic has density proportional to $v^{a-1}(1-v)^{N-a}$, the $\operatorname{Beta}(a,N-a+1)$ law.

\emph{Activation.}
All 120 initial admissions use the same cutoff, so their population ranks divided by $q_0$ are IID uniforms on $(0,1)$. At admission 120 the second largest is the 119th smallest. Consequently
\[
 R_{120}=q_{120}/q_0\sim\operatorname{Beta}(119,2).
\]
Given $q_{120}$, the 118 lower ranks form an unordered sample of independent uniforms on $(0,q_{120})$. This establishes the conditional law at activation. Before activation it follows directly from the fixed cutoff.

\emph{Plateaus and jumps.}
Suppose the conditional law holds at $n-1\ge120$. The new rank lies strictly below $q_{n-1}$ and joins the lower sample independently given $\mathcal C_{n-1}$. Exactly $k_{n-1}$ old ranks lie at or above the cutoff, including the cutoff itself. If $k_n=k_{n-1}$, the same order statistic remains in place, so $q_n=q_{n-1}$ and the conditional law persists.

At $n=50j$ for $j=3,\ldots,14$, the descending rank rises from $j-1$ to $j$. After insertion there are $50j-(j-1)=49j+1$ ranks below the previous cutoff. The new cutoff is their maximum. Hence
\[
 R_{50j}=q_{50j}/q_{50j-1}\sim\operatorname{Beta}(49j+1,1)
 \quad\text{conditionally on }\mathcal C_{50j-1}.
\]
The order-statistic fact restores the conditional law below the new cutoff. Each ratio has a conditional distribution independent of all previous cutoffs, which determine the earlier ratios. The twelve factors are therefore mutually independent and independent of $R_{120}$. The final jump occurs at 700 and $q_{701}=\cdots=q_{720}=q_{700}$.

\emph{Next draw.}
Multiplying the means of the independent factors gives
\[
\begin{aligned}
\Pr(X_{T_{720}+1}\ge\tau_{720})&=1-\mathbb E[q_{720}]\\
 &=1-\frac{49}{50}\frac{119}{121}
      \prod_{j=3}^{14}\frac{49j+1}{49j+2}\\
 &=\frac{98{,}578{,}045{,}798{,}143}{1{,}411{,}200{,}788{,}538{,}200}
 \simeq 6.985402\%.
\end{aligned}
\]
Once evictions begin, the age of a retained value determines when it leaves. The unordered-sample argument does not justify restarting this product after a replacement.

\emph{Relation to growing-sample selection.}
Restrict attention to arrivals with $U_t<q_0$ and reverse the ranking via $-\log(U_t/q_0)$. Larger transformed values are now preferred. The corresponding rank in Janson's convention is $\rho(n)=n-k_n+1$, with $n+1$ admitting every eligible arrival during warm-up. Janson~\cite{janson2019hiring} allows this rank to stay fixed or increase by one (Eq.~(1.1)). His Lemmas~3.2--3.4 describe the related threshold increments for those steps. Here $\rho(119)=120$ and $\rho(120)=119$. This decrease requires the separate second-largest calculation above. The subsequent rank steps through first fill satisfy the unit-step condition.

\section{Operating points, temporal sensitivity, and episode accounting}
\subsection{Concentration of the additional alert burden}
Table~\ref{tab:m3periods} divides the 24-day series at the end of
the last target-positive day. It pairs the same timestamps under
STATIC and predicted-benign SW720 (PB). A positive minute has at
least one of the four target indicators. The absence of these indicators
defines a target-negative minute. Every such August minute carries BLACKLIST.
In the first period AE already alerted on 8,809 of 9,412 negatives
under STATIC, leaving comparatively few additional negative minutes
that PB could flag. In the second period every additional alert is a
false alert relative to the specified target union.

\begin{tableorg}[!ht]
\centering
\caption{Alert changes by August period. Supports are negative and positive minutes.
FPR is in percent, and differences in FPR and recall are in percentage points.
A dash means that recall has zero support.}
\label{tab:m3periods}
\footnotesize
\begin{fitcolumns}\begin{tabular}{llrrrrrrrr}
\toprule
Detector & Days & Neg. & Pos. & STATIC FPR & PB FPR & $\Delta$FPR & Added FP & Added TP & $\Delta$recall\\
\midrule
IF & 3--9 & 9,412 & 668 & 0.606 & 22.004 & 21.398 & 2,014 & 167 & 25.000\\
IF & 10--26 & 24,480 & 0 & 0.498 & 56.924 & 56.426 & 13,813 & 0 & --\\
AE & 3--9 & 9,412 & 668 & 93.593 & 93.753 & 0.159 & 15 & 1 & 0.150\\
AE & 10--26 & 24,480 & 0 & 30.490 & 57.357 & 26.867 & 6,577 & 0 & --\\
\bottomrule
\end{tabular}\end{fitcolumns}
\end{tableorg}

The 3--13 versus 14--26 August comparison in the main text is a
descriptive examination of the AE trajectory. The lowest daily AE
STATIC FPR after August 13 was 29/1,440 (2.014\%, August~18). Thus
the lower later rate did not establish return to the 2\% target. The
after-August-13 split was used to describe a previously examined
trajectory. It identifies neither a statistical change point nor its cause.

\subsection{Class support and deletion sensitivity}
The positive supports on August 3--9 were respectively 88, 115,
116, 114, 106, 113 and 16. The corresponding negative supports
were 1,352, 1,325, 1,324, 1,326, 1,334, 1,327 and 1,424.
Each of the remaining 17 days had 1,440 negatives and zero positives.
Table~\ref{tab:m3sensitivity} reports the range after removing a day
from both decision series and their common labels. It pools counts over
the remaining minutes before calculating each difference. For recall,
only the seven days with positives are candidates for removal. Removing
August~25 gives the smallest remaining FPR difference for IF and removing
August~24 gives the smallest for AE. Retained positive support after
one active-day omission ranges from 552 to 652.

\begin{tableorg}[!ht]
\centering
\caption{Ranges of the retained PB minus STATIC difference. FPR and recall
are measured in percentage points. The deletion leaves the recorded state
and decisions on all retained minutes intact.}
\label{tab:m3sensitivity}
\footnotesize
\begin{fitcolumns}\begin{tabular}{llrrrr}
\toprule
Detector & Omitted unit & $\Delta$FPR & Added FP & Added alerts & $\Delta$recall\\
\midrule
IF & One of 24 days & 44.906--48.525 & 14,573--15,790 & 14,740--15,935 & \\
AE & One of 24 days & 17.515--20.307 & 5,684--6,592 & 5,685--6,593 & \\
IF & One of 7 positive days & & & & 22.924--26.512\\
AE & One of 7 positive days & & & & 0--0.181\\
\bottomrule
\end{tabular}\end{fitcolumns}
\end{tableorg}

The adaptive state on a retained day may reflect observations on an earlier
omitted day. Day deletion quantifies the contribution of each day to a
fixed historical trajectory. The resulting ranges have no confidence
level or independent-deployment interpretation. We omit independent-minute
Wilson intervals because serial dependence and the common evolving state
undermine that sampling model.

\subsection{Episode duration, target overlap, and FIFO turnover}
The inclusive calendar duration starts at the first alert and ends at the
last. It includes intervening quiet minutes. Contiguous runs have no
such gaps. The five-minute-gap groups in Table~\ref{tab:m3episodedetail}
may contain target-positive minutes during quiet gaps. True alerts
count only flagged target positives. A mixed group contains both true
and false alerts. A pure false group contains false alerts and no
positive minute anywhere in its span. No observed group had false
alerts as its only alerts with its only positive minutes in quiet gaps.

\begin{tableorg}[!ht]
\centering
\caption{Five-minute-gap groups. Summed inclusive span, flagged minutes and
false-alerted minutes have different denominators from counts of groups.
TP-only and mixed refer to labels of the alerted minutes.}
\label{tab:m3episodedetail}
\footnotesize
\begin{fitcolumns}\begin{tabular}{llrrrrrrrr}
\toprule
Detector & Arm & Groups & Span (min) & Flagged (min) & FP (min) &
Pure false & Mixed & TP-only & Median span (min)\\
\midrule
IF & STATIC & 180 & 353 & 320 & 179 & 136 & 1 & 43 & 1\\
IF & PB & 801 & 22,587 & 16,314 & 16,006 & 738 & 15 & 48 & 6\\
AE & STATIC & 619 & 18,983 & 16,934 & 16,273 & 615 & 4 & 0 & 2\\
AE & PB & 413 & 28,479 & 23,527 & 22,865 & 409 & 4 & 0 & 7\\
\bottomrule
\end{tabular}\end{fitcolumns}
\end{tableorg}

The AE full-buffer maximum can be located exactly. At 08:15 on August~13
the cumulative count still equalled 720, unchanged since 06:14. The
oldest timestamp was August~3 at 00:00. The entire initial cohort was
gone at admission 1,440 (August~13 at 21:10). Full occupancy persisted
through August~26 at 23:59. The August 16--26 age summaries in the main
text therefore describe bins after a complete turnover. They are a
calendar subperiod of this stream, with no stationarity assumption.
The longest uninterrupted observed periods without admission were
438 minutes for IF and 752 for AE. Across 34,559 observed one-minute
transitions the rates of strict threshold decreases were 1.2691 and
0.7153 per elapsed hour, respectively. Per admission with an observed
successor these were 731/18,245 and 412/11,033. Full-buffer ages use
post-observation state. The records give the threshold applied before that
minute's decision. The empirical cutoff ranks use labels and scores
from the complete August interval, including observations later than the
displayed minute.

\section{Additional comparisons}
\subsection{IF operating points and AE validation sensitivity}
Table~\ref{tab:m3controls} distinguishes validation selection within
each IF admission policy from predeclared matched diagnostics on seed~7.
STATIC uses the fixed calibration cutoff. Validation selected
STATIC under both predicted-benign and oracle admission and selected
EWMA under all admission. The all-admission EWMA had validation FPR
0.453\% and recall 23.872\%. Predicted-benign and oracle STATIC had
validation FPR 0.440\% and recall 21.834\%. All three SW rows use the
same matched window length and quantile update with different admitted
sets. Only the oracle uses contemporaneous target labels. Its full-buffer
age had a maximum of 835 minutes, versus exactly 719 minutes at every
full all-admission SW state. Admitting all scores passes the right tail
and target-positive observations into the buffer. Admitting target negatives
excludes the four target classes while retaining high-scoring minutes outside them.
Each change also alters admission throughput, so the differences do not
separately identify the effects of age, censoring and contamination.

\begin{tableorg}[!ht]
\centering
\caption{IF results by selection role on the August stream.
PB means predicted-benign, and oracle admits target negatives. All
SW settings and the EWMA use $W=720$. The EWMA uses $\lambda=0.20$.
The static rows for the two selected roles coincide.}
\label{tab:m3controls}
\footnotesize
\begin{fitcolumns}\begin{tabular}{lllrrrr}
\toprule
Role & Admission policy & Update & FP & TP & FPR (\%) & Recall (\%)\\
\midrule
Validation-selected & PB / oracle & STATIC & 179 & 141 & 0.528 & 21.108\\
Validation-selected & All & EWMA & 673 & 149 & 1.986 & 22.305\\
\midrule
Matched diagnostic & PB & SW & 16,006 & 308 & 47.226 & 46.108\\
Matched diagnostic & All & SW & 665 & 148 & 1.962 & 22.156\\
Matched diagnostic & Oracle & SW & 833 & 174 & 2.458 & 26.048\\
\bottomrule
\end{tabular}\end{fitcolumns}
\end{tableorg}

For the seed-7 AE with latent width 78, validation FPR and recall were 86.04\% and 97.23\% under STATIC and 86.82\% and 97.67\% under matched PB-SW720. Eleven additional AE configurations covered two other latent widths and nine other seeds. Their STATIC validation FPRs ranged from 20.62\% to 96.74\%. These sensitivity comparisons used validation data only. The archived August AE evaluation covers only STATIC and PB-SW720 for the seed-7 model with latent width 78.

\subsection{Paired IF seeds and admission controls}
Table~\ref{tab:m31seeds} compares four policies within each IF seed. The protocol specified all ten seeds and the calibration rule before evaluation. It recorded a numerical starting cutoff in advance only for seed~7. For each seed, all four policies used the same calibration-derived cutoff and the same ordered August scores for 33,892 target-negative and 668 target-positive minutes. The archived outputs document the starting cutoffs and confusion counts for all ten seeds.
STATIC misses most labelled positives even when its target-negative FPR
meets the nominal target. Seed~6 is the exception to STATIC's observed
2\% compliance. The all-admission SW720 arm exceeds 2\% on seeds 4, 6
and 9. For seed~9, 678 of 33,892 target negatives were alerted, just
above the target before rounding.

\begin{tableorg}[!ht]
\centering
\caption{Paired IF test operating points. PB, all, and oracle use matched
SW720. FPR and recall are percentages. The paired PB-minus-STATIC
change in each measure is expressed in percentage points (pp). The
all-admission EWMA run selected on validation is a separate primary-seed
comparison.}
\label{tab:m31seeds}
\footnotesize\setlength{\tabcolsep}{4pt}
\begin{fitcolumns}\begin{tabular}{crrrrrrrrrr}
\toprule
 & \multicolumn{5}{c}{Target-negative FPR} & \multicolumn{5}{c}{Target-positive recall}\\
\cmidrule(lr){2-6}\cmidrule(lr){7-11}
Seed & STATIC & PB & All & Oracle & $\Delta$ (pp) & STATIC & PB & All & Oracle & $\Delta$ (pp)\\
\midrule
0 & 0.4898 & 48.6398 & 1.8411 & 2.3014 & 48.150 & 18.713 & 47.455 & 21.856 & 24.251 & 28.743\\
1 & 0.5459 & 47.7074 & 1.9474 & 2.4460 & 47.162 & 20.958 & 46.856 & 22.305 & 24.251 & 25.898\\
2 & 0.5547 & 45.1552 & 1.8706 & 2.2719 & 44.600 & 18.563 & 48.653 & 20.509 & 25.749 & 30.090\\
3 & 0.3924 & 46.8282 & 1.8588 & 2.3929 & 46.436 & 22.605 & 62.275 & 23.204 & 35.778 & 39.671\\
4 & 0.9973 & 47.3504 & 2.0182 & 2.4873 & 46.353 & 23.503 & 51.347 & 22.006 & 26.048 & 27.844\\
5 & 0.6491 & 47.7458 & 1.9002 & 2.3486 & 47.097 & 20.659 & 42.814 & 20.958 & 23.653 & 22.156\\
6 & 3.9714 & 47.8402 & 2.4637 & 3.0450 & 43.869 & 25.898 & 43.563 & 20.060 & 22.455 & 17.665\\
7 & 0.5281 & 47.2265 & 1.9621 & 2.4578 & 46.698 & 21.108 & 46.108 & 22.156 & 26.048 & 25.000\\
8 & 0.4485 & 42.9511 & 1.7644 & 2.1746 & 42.503 & 20.659 & 50.299 & 22.156 & 26.347 & 29.641\\
9 & 0.5429 & 42.4112 & 2.0005 & 2.4490 & 41.868 & 19.910 & 47.156 & 21.707 & 26.347 & 27.246\\
\bottomrule
\end{tabular}\end{fitcolumns}
\end{tableorg}

\subsection{Stationary target-negative reference}
Each replicate used an independently initialized PCG64 stream with one
seed from 100000 through 100511. Within a seed the four starting cutoffs
all used the same 34,560 binary64 IID Uniform$(0,1)$ scores. This
common-random-number design gives 512 underlying streams and 2,048
condition-by-stream results. Each condition started with an empty FIFO,
used $W=720$, and activated at 120 admissions. Since $F(x)=x$ within
the unit interval, $q_0$ is both the initial threshold and its population
quantile. One condition fixes $q_0=0.98$ by construction. The other three
use the recorded August STATIC negative-score fractions for IF and AE
and a historical reference quantile ($q_0=0.5307152130296235$). Rounding those
anchors for display does not change the stored experimental settings.

Table~\ref{tab:m31synthetic} reports each condition's whole-stream FPR
spread, including the central range across the 512 replicate values.
Its Monte Carlo interval concerns the mean for that specified simulator.
Table~\ref{tab:m31memory} summarizes the jointly observed threshold and
memory dynamics. Age is measured in elapsed observation intervals after
each tick. For each replicate, full-buffer ages are first summarized
over ticks at full occupancy and then averaged across replicates.
The terminal empirical quantile uses the fraction of the entire
generated stream strictly below the \emph{last applied} cutoff.
The conditional next-negative probability after a block of admissions
in the exact-real theorem has a different time index from the simulation
mean over 34,560 ticks. Neither experiment provides an estimate of
performance over independent operational deployments.

\begin{tableorg}[!ht]
\centering
\caption{Whole-stream FPR on four common-random-number conditions.
FPRs, ranges and intervals are in percent, between-stream SD and Monte
Carlo SE in percentage points. The replicate range uses linearly
interpolated 2.5th and 97.5th percentiles. The MC interval for the
mean uses the standard normal 97.5th percentile (approximately $1.96$) times the SE on either side of the mean.}
\label{tab:m31synthetic}
\footnotesize\setlength{\tabcolsep}{4pt}
\begin{fitcolumns}\begin{tabular}{lrrrrlll}
\toprule
Start & Initial quantile & Mean & SD & SE & 95\% MC interval & Central replicate range & Min--max\\
\midrule
Population 2\% & 0.98000 & 45.067 & 1.050 & 0.046 & 44.976--45.158 & 43.033--47.099 & 42.318--47.717\\
IF reference & 0.99472 & 44.602 & 1.075 & 0.048 & 44.509--44.695 & 42.641--46.825 & 41.380--47.558\\
AE reference & 0.51986 & 64.197 & 0.718 & 0.032 & 64.135--64.260 & 62.852--65.706 & 62.347--66.635\\
Historical reference & 0.53072 & 63.655 & 0.718 & 0.032 & 63.592--63.717 & 62.342--64.988 & 61.658--65.929\\
\bottomrule
\end{tabular}\end{fitcolumns}
\end{tableorg}

\begin{tableorg}[!ht]
\centering
\caption{Average replicate-level threshold and FIFO summaries. The last
three columns give the means across replicates of their own full-buffer
age mean, median and maximum. Admitted and full columns are percentages
of observed ticks. There were zero upward transitions in every replicate
of all four conditions.}
\label{tab:m31memory}
\footnotesize\setlength{\tabcolsep}{4pt}
\begin{fitcolumns}\begin{tabular}{lrrrrrrr}
\toprule
Start & Strict drops & Last empirical quantile & Admitted (\%) & Full (\%) &
Age mean & Age median & Age max\\
\midrule
Population 2\% & 720.658 & 0.341388 & 54.933 & 97.809 & 1,413.3 & 1,413.2 & 2,111.7\\
IF reference & 727.221 & 0.343063 & 55.398 & 97.839 & 1,403.3 & 1,402.7 & 2,101.4\\
AE reference & 464.715 & 0.260145 & 35.803 & 95.865 & 2,074.2 & 2,074.4 & 2,774.8\\
Historical reference & 471.559 & 0.263108 & 36.345 & 95.948 & 2,044.8 & 2,045.1 & 2,743.8\\
\bottomrule
\end{tabular}\end{fitcolumns}
\end{tableorg}
\section{Provenance and interpretation of the evidence}
\subsection{Alignment of the archived evaluations}
The IF validation record and the AE partition records identify the same UGR'16 v2 dataset. Timestamps, the four target indicators and the separate context indicators agree across the two streams. The common sequence runs from August 3 at 00:00 through August 26 at 23:59 in the archive clock. The AE evaluation uses ordered row IDs 8,640--43,199. The binary64 STATIC cutoffs for the primary scorers were 0.47554924050102915 (IF) and 5.232217579782607 (AE). Applying the IF cutoff to the archived scores reproduces the confusion counts. The archive contains the AE STATIC alerts and both scorers' matched SW720 decisions. We verified hashes and sizes for 32 files and checked 24 links between archives involving those files. We used the IF turnover trace directly and reconstructed AE ages from recorded admissions.

The IF protocol distinguishes selection on labelled validation data from the matched SW720 comparison. The October 14, 2026 AE protocol specified one evaluation of the fixed model under STATIC and PB-SW720. The archived scoring record identifies both policies but gives no execution timestamp. Earlier work had already examined August. Results for multiple seeds on the same timestamps describe variation across scorers on a single network trace.

\subsection{Autoencoder training and evaluation lineage}
The seed-7 AE used a dense $134$--$128$--$78$--$128$--$134$ network with ReLU hidden layers and linear bottleneck and output layers. Stage~A minimized mean-squared reconstruction error on 61,074 fit records. The error on a later slice of 7,709 fit records reached its minimum at epoch 183. Stage~B trained a newly initialized model for 183 epochs on all 68,783 fit records. The training records identify the resulting checkpoint. The calibration and July--August validation records identify the same checkpoint and parameter values. Calibration used 14,739 target-negative minutes. Validation selected STATIC under predicted-benign admission. The archived evaluation record identifies the same Stage~B weights and fixed scaler for both specified policies. The alert score is the unsquared Euclidean reconstruction residual in standardized coordinates.

\section{Additional checks on the update rule}
\subsection{Score ties and ordering}
The archived tie audit counted 34,560 distinct binary64 score patterns for each scorer, including 33,892 among target negatives. Neither path admitted a score equal to the pre-insertion active boundary. In one AE update the inserted value itself became the new boundary. These observations describe the saved scores. They do not imply a continuous population distribution.

For IF seed~7 we replayed only the 33,892 target-negative scores in their original order and compared the result with 1,000 random permutations of these scores (PCG64 seeds 200000--200999, fixed starting cutoff). In chronological order, 15,622 minutes alerted (46.093\%). Permutations averaged 44.115\% (sample SD 1.134 percentage points, central 95\% range 42.039--46.409\%). Of the 1,000 counts, 954 were smaller, one tied and 45 were larger. Shuffling removes temporal structure and leaves a high alert fraction. The mixed path (47.226\%) includes positive minutes in the update history and lies outside this fixed-multiset comparison.

\subsection{Capacity and activation}
At tail fraction 0.02, capacities 360, 720 and 1,440 with activation at one sixth of capacity gave respective whole-stream mean FPRs of 59.138\%, 45.067\% and 31.567\% on the 512 shared Uniform streams of Section~3.3. The corresponding single IF mixed-path rates were 64.157\%, 47.226\% and 31.187\%. The activation count changes with capacity. This comparison cannot isolate a capacity effect.

At $W=720$ and $q_0=0.98$, we averaged one minus the binary64 cutoff applied immediately after admission 720 over 512 streams. With activation at 120 the mean was 6.9520\%, compared with the exact 6.985402\% in Proposition~2 (Section~\ref{sec:firstfill}). With activation at 720 it was 3.9127\%, compared with the equality value of 3.902913\% in Corollary~1 (Section~1.3). The means evaluate continuous-Uniform alert probabilities at simulated cutoffs. The actual next draws produced 25 and 16 alerts, respectively. Each of these comparisons concerns one draw per stream. Table~\ref{tab:m31synthetic} averages alert fractions over complete streams.

\subsection{Grouping and context labels}
Table~\ref{tab:gapcheck} varies the maximum number of intervening quiet minutes. The AE comparison changed direction between the tested gaps of one and three minutes. No conclusion about a two-minute gap follows. IF produced more PB groups at every tested gap. All definitions use the same underlying alert paths and allow groups to cross midnight.

\begin{tableorg}[!ht]
\centering
\caption{Groups by quiet-gap allowance. Each count uses all 34,560 August minutes. A negative difference means that selective updating produced fewer groups.}
\label{tab:gapcheck}
\small
\begin{tabular}{r rrr rrr}
\toprule
 & \multicolumn{3}{c}{Isolation Forest} & \multicolumn{3}{c}{Autoencoder}\\
\cmidrule(lr){2-4}\cmidrule(lr){5-7}
Gap (min) & STATIC & PB & Difference & STATIC & PB & Difference\\
\midrule
0 & 195 & 4,080 & 3,885 & 1,796 & 3,362 & 1,566\\
1 & 190 & 2,354 & 2,164 & 1,043 & 1,524 & 481\\
3 & 182 & 1,252 & 1,070 & 762 & 665 & $-97$\\
5 & 180 & 801 & 621 & 619 & 413 & $-206$\\
10 & 159 & 359 & 200 & 422 & 168 & $-254$\\
15 & 144 & 204 & 60 & 313 & 100 & $-213$\\
\bottomrule
\end{tabular}
\end{tableorg}

None of the 33,892 August target-negative minutes carried a positive IDPSCAN, SSHSCAN or SPAM indicator. Nine validation negatives carried IDPSCAN. All August target negatives carried BLACKLIST. The absence of other indicators provides no independent benign adjudication.
\end{document}